\documentclass[a4paper,12pt]{article}
\pdfoutput=1
\usepackage[T1]{fontenc}
\usepackage{comment}
\usepackage{jcappub}
\usepackage{subcaption}
\usepackage{hyperref}
\usepackage{graphicx}
\usepackage{xcolor}
\usepackage{amssymb,amsmath,bm}
\usepackage[utf8]{inputenc}
\usepackage[export]{adjustbox}
\hypersetup{colorlinks=true, citecolor=blue}
\usepackage{multirow}
\usepackage{subcaption}
\usepackage{amsfonts}
\usepackage{siunitx}
\usepackage{booktabs}
\usepackage{mathtools}
\usepackage{placeins}
\usepackage{anyfontsize}
\usepackage{float}
\usepackage{mathrsfs}
\usepackage{cancel}
\allowdisplaybreaks

\def\be{\begin{equation}}
\def\ee{\end{equation}}
\def\ba{\begin{eqnarray}}
\def\ea{\end{eqnarray}}

\newcommand{\LCDM}{\ensuremath{\Lambda\mathrm{CDM}}}

\newcommand{\h}{\mkern1.5mu}

\newcommand{\CITE}[1]{[{\bf CITE}]}
\definecolor{darkviolet}{rgb}{0.58, 0.0, 0.83}

\usepackage[outercaption]{sidecap}
\usepackage{subfiles}

\usepackage[toc, page]{appendix}
\usepackage{tikz}
\usetikzlibrary{calc, intersections, through, arrows, backgrounds}
\usetikzlibrary{arrows.meta}

\hypersetup{
    colorlinks=true,
    citecolor=blue,
    linkcolor=blue,
    linktoc=page
}

\usepackage{graphicx}

\usepackage[normalem]{ulem}

\title{\fontsize{20}{32}\selectfont{Nonlinear Scales in Luminal Horndeski II: Introducing PyREFT
\vspace{-0.2in} \\}}

\author[a]{\fontsize{15}{25}\selectfont Dani de Boe, Stan Verhoeve, Alessandra Silvestri}

\affiliation[a]{Institute Lorentz, Leiden University, PO Box 9506, Leiden 2300 RA, The Netherlands}

\emailAdd{\textcolor{blue}{deboe@lorentz.leidenuniv.nl}}

\abstract{Precision tests of gravity with large-scale structure require accurate predictions for the nonlinear matter power spectrum beyond \LCDM{}. We present \texttt{PyREFT}, a Python implementation of the halo-model reaction framework, which combines spherical collapse and the halo model with one-loop perturbation theory. The reaction calculation is decoupled from its inputs: the background, linear perturbations, and linear power spectrum can be computed internally for benchmark models or supplied externally (e.g., by an Einstein--Boltzmann solver), while the one-loop spectrum can be provided by an external code, supporting both standard perturbation theory (SPT) and the effective field theory of large-scale structure (EFTofLSS). The current implementation targets Vainshtein-screened luminal Horndeski theories in both the EFTofDE and covariant formulations. Comparisons with $N$-body simulations of the cubic Galileon and EFTofDE $\alpha_i\propto\Omega_{\rm DE}$ models show agreement at the $1\%$ level for $k\lesssim0.4\,h\,{\rm Mpc}^{-1}$ and at the $2\%$ level for $k\lesssim0.8\,h\,{\rm Mpc}^{-1}$, with deviations of $3$--$5\%$ at $k\sim1$--$3\,h\,{\rm Mpc}^{-1}$.}

\begin{document}

\maketitle

\section{Introduction}
\label{sec:introduction}

The new generation of large-scale structure (LSS) surveys is now operational, delivering high-precision cosmological data over unprecedented volumes~\cite{Euclid:2019clj,LSSTScience:2009jmu,DESI:2016fyo}. A significant fraction of their constraining power on the growth of structure, dark energy, and neutrino masses resides at small scales, deep in the nonlinear regime. Fully exploiting these data therefore hinges on accurate modeling of small-scale dynamics. This challenge is particularly acute in modified gravity, where nonlinear interactions alter structure formation and screening mechanisms suppress deviations from General Relativity (GR) on small scales~\cite{Vainshtein:1972sx,Khoury:2003aq,Hu:2007nk}.

A number of complementary approaches have been developed to describe nonlinear structure formation within \LCDM{}. Standard perturbation theory (SPT)~\cite{Bernardeau:2001qr} provides systematic loop corrections, while the effective field theory of large-scale structure (EFTofLSS)~\cite{Baumann:2010tm,Carrasco:2012cv,Foreman:2015lca} accounts for unresolved short-scale physics through counterterms. Implemented in codes such as \texttt{PyBird}~\cite{DAmico:2020kxu}, these approaches extend perturbative predictions into the quasi-linear regime and enable robust constraints from spectroscopic galaxy clustering~\cite{DAmico:2019fhj,Ivanov:2019pdj,Philcox:2020vvt,DESI:2024mwx}. Photometric probes, such as tomographic galaxy clustering and weak lensing, require predictions further into the nonlinear regime, which are typically obtained from $N$-body simulations or the halo model~\cite{Cooray:2002dia,Sheth:1999mn}. Simulations provide the benchmark for both approaches, but are too expensive to scan parameter space directly.

These methods have been extended to modified gravity. SPT and EFTofLSS have been adapted to $f(R)$ gravity~\cite{Koyama:2009me,Taruya:2013quf,Bose:2016qun,Aviles:2017aor}, nDGP~\cite{Piga:2022mge,Bose:2016qun}, and phenomenological extensions of \LCDM{}~\cite{Moretti:2023drg,Brando:2026pff}; most recently, one-loop EFTofLSS modeling has been implemented in \texttt{PyBird} for Vainshtein-screened luminal Horndeski models, formulated either within the effective field theory of dark energy (EFTofDE) or covariantly~\cite{Verhoeve:2026gtt}. On the nonlinear side, $N$-body codes such as \texttt{ECOSMOG}(-\texttt{EFT})~\cite{Li:2011vk,Ganjoo:2026ugf}, \texttt{PySCo}(-\texttt{EFT})~\cite{Breton:2024euo,Ganjoo:2026ugf}, and \texttt{EFT-RAMSES}~\cite{Teyssier:2001cp,Woodcock:2026lpv} model fully nonlinear dynamics and screening~\cite{Puchwein:2013lza,Winther:2015wla,Arnold:2019vpg}, but their cost restricts the range of models that can be explored. This motivates semi-analytical frameworks that retain high accuracy at low computational cost. A prominent example is the halo-model reaction approach implemented in \texttt{ReACT}~\cite{Cataneo:2018cic,Cataneo:2019fjp,Bose:2020wch,Bose:2022vwi},\footnote{\url{https://github.com/nebblu/ACTio-ReACTio}} which models the nonlinear matter power spectrum in modified gravity as a correction (the reaction) to that of a \LCDM{} pseudo cosmology. The pseudo spectrum can then be taken from simulations, emulators, or fitting functions; see Refs.~\cite{Bose:2021mkz,Carrilho:2021rqo,Atayde:2024tnr,Bose:2024qbw,Bose:2018zpk} for further developments.

In Paper~I~\cite{deBoe:2026uzq}, we developed a reaction-based framework and illustrated it with qualitative trends for specific $\alpha_i \propto \Omega_{\rm DE}$ models over a physically motivated range of transition scales $k_\star$, without explicitly determining this scale through one-loop matching. In this paper, we present \texttt{PyREFT}, which refines and extends this framework in three main ways. Relative to Paper~I and \texttt{ReACT}, \texttt{PyREFT}: (i) incorporates Vainshtein screening (in the one-halo term and $k_\star$) for general luminal Horndeski models; (ii) accepts background, linear perturbations, and linear spectra from external solvers, such as $\mathcal{H}$--\texttt{EFTCAMB}~\cite{Hu:2013twa,Raveri:2014cka,Ye:2026qqf}, including user-provided spline interpolants, allowing phenomenological EFTofDE parametrizations and covariant models to be treated within the same reaction pipeline; and (iii) accepts one-loop spectra from external perturbation-theory codes, including those incorporating EFTofLSS counterterms, e.g. through the extension of \texttt{PyBird} to EFTofDE~\cite{Verhoeve:2026gtt}. The results presented in this paper use SPT to facilitate comparison with \texttt{ReACT}.

We use \texttt{PyREFT} to move beyond the qualitative predictions of Paper~I and provide a quantitative validation against $N$-body simulations for the Vainshtein-screened $\alpha_i \propto \Omega_{\rm DE}$ models of Ref.~\cite{Ganjoo:2026ugf}. To our knowledge, this is the first validation of these models against $N$-body simulations using a reaction-based framework. We further demonstrate its applicability to other benchmark models by comparing our results with \texttt{ReACT} and new \texttt{EFT-RAMSES} simulations of the cubic Galileon.

The paper is organized as follows. Sec.~\ref{Sec:pert-eqs} introduces the reaction approach and the perturbation equations, and Sec.~\ref{Sec:models} the models implemented in \texttt{PyREFT}. Sec.~\ref{Sec:methods} describes the framework, and Sec.~\ref{Sec:testing} presents the tests against \texttt{ReACT} and $N$-body simulations. We conclude in Sec.~\ref{Sec:conclusion}.

\section{Reaction approach and perturbation equations}
\label{Sec:pert-eqs}

The halo-model reaction method, introduced in Ref.~\cite{Cataneo:2018cic}, provides an efficient way to predict the nonlinear matter power spectrum of a modified gravity (MG) model. It does so by correcting the nonlinear power spectrum of a \LCDM{} pseudo cosmology, to account for the non-linear effects intrinsic to MG. Multiplying the pseudo spectrum by the reaction function, $\mathcal{R}(k,z)$, yields $P_{\rm NL}^{\rm MG}$. At the target redshift $z_f$, the pseudo cosmology is chosen to match the MG model’s linear power spectrum, $P_L^{\mathrm{pseudo}}(k,z_f)=P_L^{\rm MG}(k,z_f)$. Its nonlinear power spectrum can be obtained from $N$-body simulations or a prescription such as \texttt{HMcode}.

The reaction is constructed combining  information from three dynamical regimes: linear evolution sets the growth of perturbations and relates the real and pseudo cosmologies; spherical collapse supplies the halo mass function and one-halo term; and perturbation theory anchors the reaction in the quasi-linear regime. For massless neutrinos, the reaction can be expressed in terms of the halo model as~\cite{Cataneo:2018cic}
\begin{equation}\label{eq:reaction-hm}
\mathcal{R}(k,z) =
\frac{
\left[(1-\mathcal{E}(z))e^{-k/k_\star(z)} + \mathcal{E}(z)\right]
P_L^{\mathrm{pseudo}}(k,z)
+ P_{1h}^{\mathrm{MG}}(k,z)
}{
P_L^{\mathrm{pseudo}}(k,z)
+ P_{1h}^{\mathrm{pseudo}}(k,z)
},
\end{equation}
where $P_{1h}$ denotes the one-halo term, while the large-scale ratio is given by
\begin{equation}
\mathcal{E}(z) =
\lim_{k \to 0}
\frac{P_{1h}^{\mathrm{MG}}(k,z)}
     {P_{1h}^{\mathrm{pseudo}}(k,z)}\,.
\end{equation}
The transition scale $k_\star$ is fixed by requiring that, at a matching scale $\bar k$, the reaction equals the ratio of the one-loop plus one-halo spectra~\cite{Cataneo:2018cic},
\begin{equation}\label{eq:matching}
\mathcal{R}(\bar{k},z) =
\frac{
P_{1-\mathrm{loop}}^{\mathrm{MG}}(\bar{k},z)
+ P_{1h}^{\mathrm{MG}}(\bar{k},z)
}{
P_{1-\mathrm{loop}}^{\mathrm{pseudo}}(\bar{k},z)
+ P_{1h}^{\mathrm{pseudo}}(\bar{k},z)
}\,,
\end{equation}
which, combined with Eq.~(\ref{eq:reaction-hm}), gives
\begin{align}\label{eq:kstar}
k_\star(z) &=
-\bar{k}
\left[
\ln\!\left(
\frac{A(\bar{k},z)}{P_L^{\mathrm{pseudo}}(\bar{k},z)}
-\mathcal{E}(z)
\right)
-\ln\!\left(1-\mathcal{E}(z)\right)
\right]^{-1},
\\
A(\bar k,z) &= \mathcal{R}(\bar k,z)
\left[
P_L^{\mathrm{pseudo}}(\bar k,z)
+P_{1h}^{\mathrm{pseudo}}(\bar k,z)
\right]-P_{1h}^{\mathrm{MG}}(\bar k,z), \notag
\end{align}
with $\mathcal{R}(\bar k,z)$ given by Eq.~(\ref{eq:matching}). For the comparisons below, we adopt the default value $\bar{k} = 0.06\,h\,\mathrm{Mpc}^{-1}$, following Ref.~\cite{Cataneo:2018cic}. Although we checked that its impact is sub-percent for the models and redshifts considered here, users should generally choose $\bar{k}$ within the SPT validity range while avoiding excessive exponential sensitivity associated with $k_\star$; similar considerations apply to future EFTofLSS applications. The one-loop spectra entering Eq.~(\ref{eq:matching}) are discussed below and in more detail in Ref.~\cite{Verhoeve:2026gtt}.

We consider scalar perturbations around a spatially flat Friedmann--Lema\^itre--Robertson--Walker (FLRW) background in Newtonian gauge,\footnote{Ref.~\cite{deBoe:2026uzq} uses the opposite convention, $\Phi\leftrightarrow\Psi$.}
\begin{equation}\label{eq:Newtonian_gauge}
ds^2 = -(1+2\Phi(t,\vec{x}))dt^2 + a^2(t)(1-2\Psi(t,\vec{x}))\delta_{ij}dx^i dx^j.
\end{equation}

For the evolution of non-relativistic matter, the modification of gravity relevant to the present calculation can be encoded in the Poisson equation for the Newtonian potential~\cite{Pogosian:2010tj}
\begin{equation}\label{eq:mod_Poisson}
\nabla^2 \Phi = \frac{a^2}{2m_0^2}\mu\,\rho_m\delta_m,
\end{equation}
where $m_0^2=(8\pi G)^{-1}$ is the fixed Planck mass and $\delta_m\equiv(\rho_m-\bar\rho_m)/\bar\rho_m$ is the matter density contrast. The function $\mu$ is the effective gravitational coupling of non-relativistic matter, with $\mu=1$ in GR. In general, it depends on the matter configuration through the nonlinear interactions responsible for screening. In the linear regime, $\mu$ is independent of the density perturbation; we denote this limit by $\mu^{\rm L}$, and it governs linear growth. The nonlinear coupling $\mu^{\rm NL}$ retains the screening interactions and enters the spherical-collapse calculation.

At linear order, $\delta_m(\vec{x},a)=D(a)\delta_m(\vec{x},a_i)/D(a_i)$, with
\begin{equation}
\label{eq:delta_linear}
D'' + \left(2 + \frac{H^\prime}{H}\right) D'
- \frac{3\Omega_{m,0}H_0^2}{2a^3 H^2}\,\mu^{\mathrm{L}}\,D  = 0,
\end{equation}
initialized in matter domination with the Einstein--de Sitter (EdS) conditions $D(a_i)=D'(a_i)=a_i$. Here, primes denote derivatives with respect to $\ln a$, and $\Omega_{m,0}$ is the present-day matter density parameter.

At the nonlinear level, the evolution of a spherical top-hat overdensity is governed by
\begin{equation}\label{eq:nonlin-deltam}
    \delta_m'' + \left(2 + \frac{H^\prime}{H} - \frac{4}{3(1+\delta_m)}\delta_m'\right) \delta_m' - \frac{3\Omega_{m,0}H_0^2}{2a^3 H^2}\,\mu^{\mathrm{NL}}\,(1+\delta_m)\delta_m  = 0.
\end{equation}
The collapse, virialization and one-halo calculation follows Paper~I~\cite{deBoe:2026uzq}. The only difference is that we now define the critical density using the $\Lambda$CDM linear growth factor, $\delta_c(a) \equiv D_\Lambda(a)\delta_{m,i}/D_\Lambda(a_i)$, with $\delta_{m,i}$ determined by shooting on Eq.~(\ref{eq:nonlin-deltam}) to obtain collapse at $a$, and define $\sigma_M$ consistently~\cite{Cataneo:2018cic}. The two conventions are equivalent for scale-independent models, while this choice also accommodates future applications to scale-dependent models (e.g., $f(R)$ in App.~\ref{app:fR}).

The one-loop input requires the expansion of the Poisson equation up to third order in Fourier space~\cite{Cusin:2017mzw,Cusin:2017wjg},
\begin{align} 
\label{eq:sec2.poisson_fourier} -\frac{k^2}{a^2 H^2} \Phi(\vec{k}, a) &= \mu_{\Phi} \frac{3 \Omega_m}{2} \delta(\vec{k}, a) \notag \\ &\quad + \mu_{\Phi,2} \left( \frac{3 \Omega_m}{2} \right)^2 \int_{\vec{k}_1} \int_{\vec{k}_2} (2\pi)^3 \delta_D(\vec{k} - \vec{k}_{12}) \, \tilde{\gamma}_2(\vec{k}_1, \vec{k}_2) \delta(\vec{k}_1, a) \delta(\vec{k}_2, a) \notag \\ &\quad + \mu_{\Phi,3} \left( \frac{3 \Omega_m}{2} \right)^3 \int_{\vec{k}_1} \int_{\vec{k}_2} \int_{\vec{k}_3} (2\pi)^3 \delta_D(\vec{k} - \vec{k}_{123}) \, \tilde{\gamma}_3(\vec{k}_1, \vec{k}_2, \vec{k}_3) \notag \\ &\qquad \qquad \hspace{3.2cm} \times \delta(\vec{k}_1, a) \delta(\vec{k}_2, a) \delta(\vec{k}_3, a)  \\ &\quad + \mu_{\Phi,22} \left( \frac{3 \Omega_m}{2} \right)^3 \int_{\vec{k}_1} \int_{\vec{k}_2} \int_{\vec{q}_1} \int_{\vec{q}_2} (2\pi)^3 \delta_D(\vec{k} - \vec{k}_{12})(2\pi)^3 \delta_D(\vec{k}_2 - \vec{q}_{12}) \notag \\ &\qquad \qquad \hspace{3.2cm} \times \tilde{\gamma}_2(\vec{k}_1, \vec{k}_2) \tilde{\gamma}_2(\vec{q}_1, \vec{q}_2) \delta(\vec{k}_1, a) \delta(\vec{q}_1, a) \delta(\vec{q}_2, a) \, \notag , 
\end{align} 
where $\int_{\vec{k}}\equiv \int d^3 \vec{k}/(2\pi)^3$, $\vec{k}_{1\dots n}\equiv \sum_{i=1}^{n}\vec{k}_i$, and $\Omega_m \equiv \bar{\rho}_m/(3M_\star^2 H^2)$ is defined with the running Planck mass $M_\star$. The interaction vertices are\footnote{The tilde distinguishes them from the \texttt{ReACT} kernels $\gamma_{2,3}$ of App.~\ref{app:kernel_comparison}.}
\begin{align}
\tilde{\gamma}_2(\vec{k}_1,\vec{k}_2)
&= 1 - \frac{(\vec{k}_1 \cdot \vec{k}_2)^2}{k_1^2 k_2^2},
\\
\tilde{\gamma}_3(\vec{k}_1,\vec{k}_2,\vec{k}_3)
&= \frac{1}{k_1^2 k_2^2 k_3^2}
\Big[
k_1^2 k_2^2 k_3^2
+ 2(\vec{k}_1 \cdot \vec{k}_2)
(\vec{k}_1 \cdot \vec{k}_3)
(\vec{k}_2 \cdot \vec{k}_3)
\notag \\
&\qquad \qquad \hspace{0.3cm}
- (\vec{k}_1 \cdot \vec{k}_3)^2 k_2^2
- (\vec{k}_2 \cdot \vec{k}_3)^2 k_1^2
- (\vec{k}_1 \cdot \vec{k}_2)^2 k_3^2
\Big].
\end{align}
Here, $\mu_\Phi$ is the linear modification, while $\mu_{\Phi,2}$, $\mu_{\Phi,22}$, and $\mu_{\Phi,3}$ encode the nonlinear scalar interactions entering the second- and third-order kernels. In \LCDM{}, $\mu_\Phi=1$ and $\mu_{\Phi,2}=\mu_{\Phi,22}=\mu_{\Phi,3}=0$. We derive these functions in the quasi-static approximation (QSA) and non-relativistic limit, focusing on scale-independent modifications with Vainshtein screening; expressions for other screening mechanisms can be found in Refs.~\cite{Koyama:2009,Bose:2016qun}. The resulting one-loop spectrum is computed with the modified-gravity extension of \texttt{PyBird}~\cite{Verhoeve:2026gtt}, which uses the exact time-dependent kernels for Vainshtein-screened luminal Horndeski models; see that reference for the implementation and full expressions. Here we use the real-space matter power spectrum, for which $c_{\mathrm{ct}}$ is the only EFTofLSS counterterm, with $c_{\rm ct}=0$ recovering SPT. The reaction formalism is formulated for the nonlinear matter spectrum; redshift-space extensions are beyond the scope of this work.

\section{Models}
\label{Sec:models}

\texttt{PyREFT} is built to compute the nonlinear matter power spectrum for \emph{general luminal Horndeski theories that exhibit Vainshtein screening}. In the current implementation, these models can be described either phenomenologically in the EFTofDE basis or directly through their covariant action. We have also implemented benchmark modified-gravity theories with established nonlinear prescriptions (nDGP, cubic Galileon), to allow comparison with other methods, and models that modify only the background expansion (CPL, QCDM). Except for the latter class, we focus on Vainshtein screening, for which
\begin{align}\label{eq:vain}
\mu^{\mathrm{NL}} &= \frac{m_0^2}{M_\star^2}
+ 2 \left(\mu^{\mathrm{L}} - \frac{m_0^2}{M_\star^2}\right)
\frac{R_{\rm TH}^3}{R_V^3}
\left(\sqrt{1+\frac{R_V^3}{R_{\rm TH}^3}} - 1 \right),
\end{align}
where $R_V$ is the Vainshtein radius and $R_{\rm TH}$ the radius of the top-hat overdensity. As a scale-dependent test case, we also implement Hu--Sawicki $f(R)$ gravity (App.~\ref{app:fR}) and find sub-percent agreement with \texttt{ReACT} for the one-halo term. A full reaction benchmark is not included because the one-loop input used here assumes scale-independent kernels.

\subsection{Luminal Horndeski models: EFT and covariant formalism}

In the EFTofDE formulation~\cite{Bloomfield:2013efa,Gleyzes:2013ooa}, luminal Horndeski theories are described by the three time-dependent functions $\alpha_K$, $\alpha_B$, and $\alpha_M$, with $\alpha_T=0$~\cite{Bellini:2014fua}. Our convention for $\alpha_B$ is $-1/2$ times that of~\cite{Bellini:2012qn}.

For the covariant luminal Horndeski models, we consider the Horndeski action
\begin{equation}\label{eq:Horndeskie}
S = \int d^4 x \, \sqrt{-g} \sum^5_{i=2} \mathcal{L}_i,
\end{equation}
with the Lagrangians $\mathcal{L}_i$ given by 
\begin{equation}
\begin{aligned}
\mathcal{L}_2 &= G_2(\phi,X), \qquad & \mathcal{L}_3 &= -G_3(\phi,X)\Box \phi, \\
\mathcal{L}_4 &= G_4(\phi)\,R, \qquad & \mathcal{L}_5 &= 0.
\end{aligned}
\end{equation}
where $R$ is the Ricci scalar, $\Box \phi \equiv \nabla_\mu \nabla^\mu \phi$, and $G_i$ are functions of the scalar field $\phi$ and of $X \equiv -\tfrac{1}{2}\nabla^\mu \phi \nabla_\mu \phi$. A given set of Horndeski functions $\{G_i\}$ and their derivatives uniquely determines the EFTofDE functions~\cite{Bellini:2014fua}.

In the large-$k$ limit, the linear modification is~\cite{Pogosian:2016pwr}
\begin{equation}
\mu^{\mathrm{L}} = \frac{m_0^2}{M_\star^2}\left[1 + \frac{2}{\alpha c_s^2}\left(\alpha_M -\alpha_B \right)^2 \right],
\qquad
\alpha c_s^2 = 2\left[(1+\alpha_B)\left(\alpha_M - \alpha_B - \frac{H'}{H}\right) - \alpha_B' - \frac{3}{2}\Omega_m\right],
\end{equation}
with $\alpha \equiv \alpha_K + 6\alpha_B^2$. For Vainshtein-screened models, or phenomenological models with an assumed Vainshtein-type nonlinear completion,~\cite{deBoe:2026uzq}\footnote{For overdensities, $R_{\rm TH}^3/R_V^3\geq0$ implies $(\alpha_M-\alpha_B)(\alpha_M-2\alpha_B)\geq0$~\cite{deBoe:2026uzq}. Including voids relaxes this to $1+R_{\rm TH}^3/R_V^3\geq0$~\cite{Moretti:2026axy}.}
\begin{equation}
\frac{R_{\rm TH}^3}{R_V^3}
=
\left(\frac{H}{H_0}\frac{m_0}{M_\star}\right)^2
\frac{a^3}{\delta_m \h \Omega_{m,0}}
\frac{(\alpha_M - \alpha_B)^3}
{2(\alpha_M - 2\alpha_B)(m_0^2/M_\star^2-\mu^{\mathrm{L}})^2},
\end{equation}
and the nonlinear Poisson equation is described by~\cite{Cusin:2017mzw,Taule:2024bot}
\begin{align}
\label{eq:mu-phi-eqs}
\mu_{\Phi}
&= \frac{M_\star^2}{m_0^2}\mu^{\mathrm{L}},
&\quad
\mu_{\Phi,2}
&= \frac{4(\alpha_M - 2\alpha_B)(\alpha_B - \alpha_M)^3}{(\alpha c_s^2)^3},
\nonumber\\
\mu_{\Phi,22}
&= \frac{4(\alpha_M - 2\alpha_B)^2 (\mu_{\Phi}-1)^2}{(\alpha c_s^2)^3},
&\quad
\mu_{\Phi,3}
&= 0\,,
\end{align}
where $\mu_{\Phi,3}=0$ follows from luminality.

In the standard workflow (Sec.~\ref{Sec:methods}) we implement two EFTofDE parametrizations, assuming a \LCDM{} background and a Vainshtein-type nonlinear completion:
\begin{equation}\label{eq:alpha_param}
\alpha_i(a) = \alpha_{i,0}\,
\frac{\Omega_{\rm DE}(a)}{\Omega_{\rm DE}(a=1)},
\qquad
\alpha_i(a) = \alpha_{i,0}\,a^{n_i},
\qquad i\in\{K,B,M\},
\end{equation}
where $\Omega_{\rm DE}\equiv\rho_{\rm DE}/(3m_0^2H^2)$ and $n_i$ are free indices. We refer to these as the $\alpha_i\propto\Omega_{\rm DE}$ and $\alpha_i\propto a^{n_i}$ models.\footnote{$\mathcal{H}$--\texttt{EFTCAMB} uses $\alpha_i(a)=\alpha_{i,0}\,\Omega_{\rm DE}(a)$~\cite{Ye:2026qqf}; the two conventions are related by $\alpha_{i,0}\to\alpha_{i,0}/\Omega_{\rm DE}(a=1)$. We use Eq.~(\ref{eq:alpha_param}) to match Ref.~\cite{Ganjoo:2026ugf}.}

\subsection{CPL}

The Chevallier--Polarski--Linder (CPL) model~\cite{Chevallier:2000qy,Linder:2002et}, of renewed interest in light of DESI results~\cite{DESI:2024kob,DESI:2024aqx,DESI:2024mwx,DESI:2025fii,DESI:2025zpo,DESI:2025zgx}, has dark energy equation of state $w(a) = w_0 + w_a(1-a)$ and
\begin{equation}
\frac{H}{H_0} =
\sqrt{\Omega_{m,0} \, a^{-3} + \Omega_{r,0} \, a^{-4} + (1-\Omega_{m,0}-\Omega_{r,0})\, a^{-3(1+w_0+w_a)} \, e^{3w_a(a-1)}}.
\end{equation}
Gravity is unmodified: $\mu^{\mathrm{NL}} = \mu^{\mathrm{L}} = \mu_\Phi = 1$ and $\mu_{\Phi,2} = \mu_{\Phi,22} = \mu_{\Phi,3} = 0$.

\subsection{nDGP}

The Dvali--Gabadadze--Porrati (DGP) model modifies gravity by embedding our 4D Universe in a 5D bulk~\cite{Dvali:2000hr}. Its normal branch (nDGP) is stable but requires dark energy, and is characterized by a crossover scale $r_c$. It exhibits Vainshtein screening~\cite{Vainshtein:1972sx} and is commonly used for benchmarking against $N$-body simulations~\cite{Koyama:2005kd,Winther:2015wla,Bose:2024qbw}. 

We adopt a flat $\LCDM{}$ expansion history for nDGP, for which the linear growth is characterized by the $\beta$-function~\cite{Koyama:2007ih,Schmidt:2010},
\begin{equation}
\beta = 1 + \frac{2\Omega_{\Lambda,0} + \Omega_{m,0} \, a^{-3} + \frac{2}{3}\Omega_{r,0}\, a^{-4}}{2\sqrt{\Omega_{\mathrm{rc}}\left(\Omega_{\Lambda,0} + \Omega_{m,0} \, a^{-3} + \Omega_{r,0}\, a^{-4}\right)}}, 
\qquad \Omega_{\mathrm{rc}} \equiv \frac{1}{4(r_c H_0)^2}.
\end{equation}
The corresponding linear and nonlinear modifications are described by~\cite{Koyama:2007ih,Schmidt:2010}
\begin{equation}
\mu^{\mathrm{L}} = 1 + \frac{1}{3\beta}, \qquad
\frac{R^3_{\rm TH}}{R_V^3} = \frac{\Omega_{\mathrm{rc}}a^3}{2\delta_m \Omega_{m,0}(\mu^{\mathrm{L}} - 1)^2},
\end{equation}
while the nonlinear modifications to the Poisson equation are given by~\cite{Piga:2022mge,Bose:2016qun,Bose:2018orj}\footnote{Note that Ref.~\cite{Piga:2022mge}, which is based on Ref.~\cite{Bose:2018orj}, gives a factor of $2$ in $\mu_{\Phi,22}$, whereas a factor of $1/2$ is required for consistency with the original reference (see also App.~\ref{app:kernel_comparison}).}
\begin{align}
\mu_{\Phi} 
&= \mu^{\mathrm{L}},
&\quad
\mu_{\Phi,2} 
&= -\frac{1}{2\Omega_{\rm rc}}\left(\frac{H}{H_0}\right)^2 \left(\mu^{\mathrm{L}} - 1 \right)^3,
\nonumber\\
\mu_{\Phi,22} 
&= \frac{1}{2\Omega_{\rm rc}^2}\left(\frac{H}{H_0}\right)^4 \left(\mu^{\mathrm{L}} - 1 \right)^5,
&\quad
\mu_{\Phi,3} 
&= 0\,.
\end{align}

\subsection{Cubic Galileon: G3 and QCDM} 

The cubic Galileon (G3) is a subclass of the covariant Galileon~\cite{Deffayet:2009wt}, defined by~\cite{DeFelice:2010pv,Song:2021msd}
\begin{equation}
G_2 = \tilde{c}_2 X, \quad
G_3 = \frac{2\tilde{c}_3}{m_0 H_0^2} X, \quad
G_4 = \frac{1}{2} m_0^2, \quad
G_5 = 0,
\end{equation}
with dimensionless constants $\tilde{c}_2$ and $\tilde{c}_3$. We fix $\tilde{c}_2 = -1$ and consider the tracker solution~\cite{DeFelice:2010pv,Song:2021msd}\footnote{This corresponds to the generalized cubic covariant Galileon of Ref.~\cite{Atayde:2024tnr} with $s=2$ and $q=1/2$; other values of $s$ and $q$ can be implemented straightforwardly.}
\begin{equation}
\dot{\bar{\phi}} = \frac{m_0 H_0^2}{6\tilde{c}_3 H}, \qquad
\tilde{c}_3 = \frac{1}{6\sqrt{6 \, \Omega_{\Lambda,0}}},
\end{equation}
which modifies the expansion history to
\begin{equation}\label{eq:bg_g3}
\frac{H}{H_0} = \sqrt{\frac{\Omega_{m,0} \, a^{-3}+\Omega_{r,0} \, a^{-4}+\sqrt{\left(\Omega_{m,0} \, a^{-3}+\Omega_{r,0} \, a^{-4}\right)^{2}+4 \, \Omega_{\Lambda,0}}}{2}}\;.
\end{equation}
In EFTofDE language, the tracker is described by
\begin{equation}
\alpha_B = -\frac{\Omega_{\Lambda,0} H_0^4}{H^4} = -\frac{1}{6}\alpha_K, \qquad \alpha_M = \alpha_T = 0,
\end{equation}
so that G3 is Vainshtein screened via Eq.~(\ref{eq:vain}), with nonlinear vertices from Eq.~(\ref{eq:mu-phi-eqs}). QCDM has the G3 background, Eq.~(\ref{eq:bg_g3}), but \LCDM{}-like perturbations: all $\alpha_i=0$ and $\mu^{\rm NL}=1$.

\section{Methods}
\label{Sec:methods}

\texttt{PyREFT} combines the ingredients of Sec.~\ref{Sec:pert-eqs} in a single modular pipeline. Given the real cosmology and its pseudo counterpart, it computes the halo-model quantities, the transition scale $k_\star$, and the reaction, together with the pseudo linear spectrum. The reaction must then be combined with a nonlinear pseudo spectrum, from \texttt{HMcode}, an emulator, or simulations, to obtain the nonlinear MG spectrum.

In this section, we describe this workflow, explain the three levels of external input supported by \texttt{PyREFT}, and summarize the assumptions entering the nonlinear modeling. We then highlight the main differences with \texttt{ReACT}.

\subsection{\texttt{PyREFT}: framework overview}
\begin{figure}[H]
    \centering
    \includegraphics[width=0.97\linewidth]{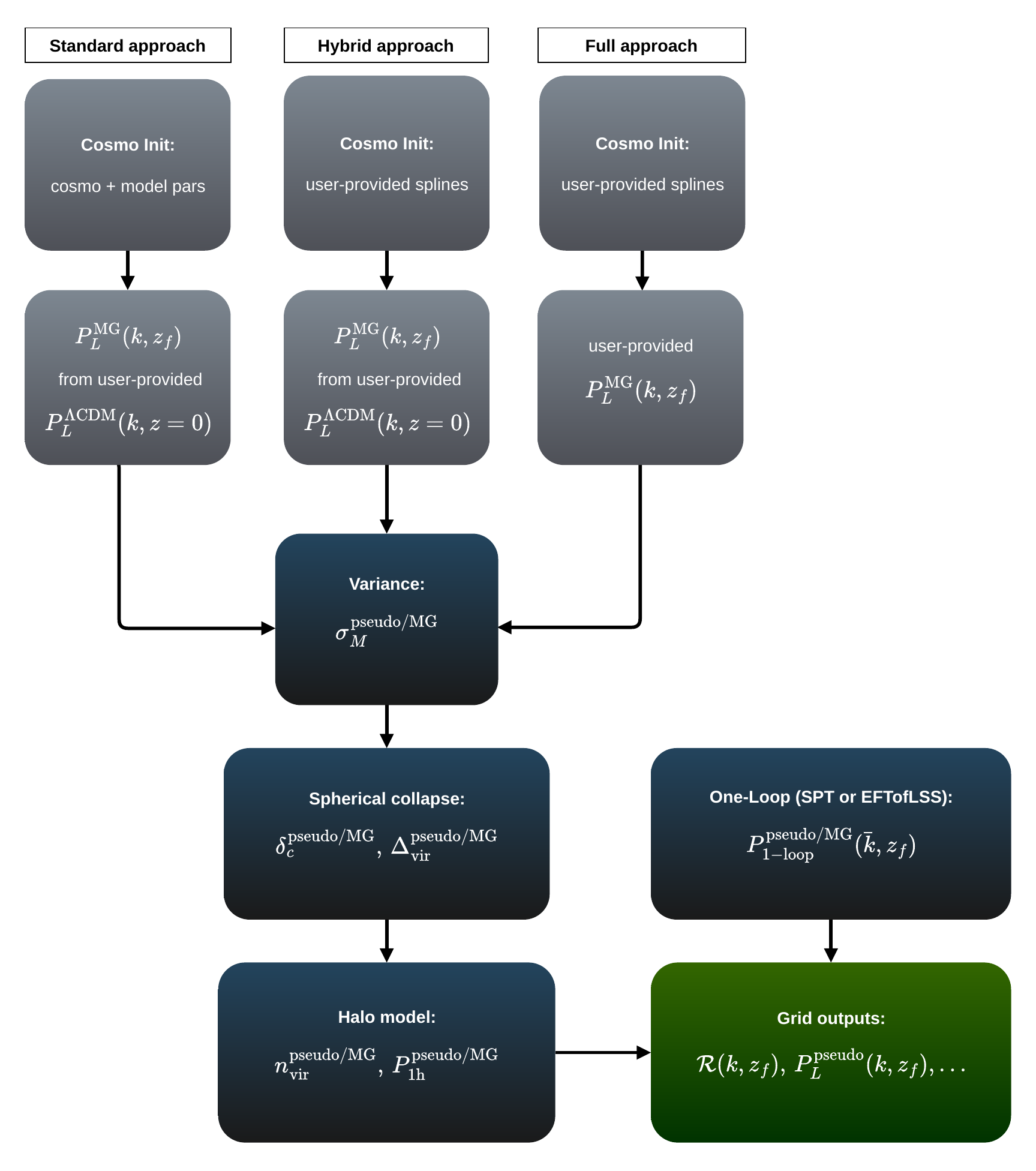}
    \caption{Schematic overview of \texttt{PyREFT}, showing the three available approaches: standard, hybrid, and full. Here, Cosmo Init denotes the initialization of the background, linear cosmology, and nonlinear vertices.}
    \label{fig:flowchart}
\end{figure}

\newpage

All three \texttt{PyREFT} workflows perform the same reaction and halo-model calculation; they differ only in how the cosmological information upstream of that calculation is supplied. This separation is useful because it allows progressively more of the linear physics to be delegated to an external Einstein--Boltzmann solver or another cosmological solver.

In the \emph{standard} approach, the user specifies the parameters of one of the internal models (the two EFTofDE parametrizations of Eq.~(\ref{eq:alpha_param}), CPL, QCDM, nDGP, G3) together with a \LCDM{} linear spectrum at $z=0$. \texttt{PyREFT} computes the background and MG functions and constructs the real and pseudo linear spectra at $z_f$ by rescaling with the corresponding growth factors. This is the workflow used for the comparisons with \texttt{ReACT} and $N$-body simulations.

The \emph{hybrid} retains the growth-rescaling construction, but the background and perturbation functions are supplied as spline interpolants, for instance from an Einstein--Boltzmann solver. The user provides the \LCDM{} functions $H/H_0$, $H'/H$, and $\Omega_m$, and the MG functions
    \begin{equation}\label{eq:user-input-cosmo}
    \left\{
    \frac{H}{H_0},\, \frac{H'}{H},\, \Omega_m,\,
    \Omega_{m,\mathrm{no}\h M_\star},\, \mu^{\rm L},\,
    \mu_{\Phi,2},\, \mu_{\Phi,22},\, \mu_{\Phi,3},\, \dots
    \right\}_{\rm MG},
    \end{equation}
    where $\Omega_{m,\mathrm{no}\h M_\star}$ denotes $\Omega_m$ with $M_\star$ replaced by $m_0$, and the ellipsis stands for model-specific functions entering $\mu^{\rm NL}$.

The \emph{full} approach goes one step further than the hybrid, by taking also the MG linear spectrum at $z_f$ from the external solver, so that it reflects the full evolution of the perturbations rather than QSA growth rescaling.

In the hybrid and full workflows, \texttt{PyREFT} currently supports Vainshtein-screened luminal Horndeski models, with $\mu^{\rm NL}$ given by Eq.~(\ref{eq:vain}). The nonlinear modification can also be set to its GR value ($\mu^{\rm NL}=1$) or its linearized value ($\mu^{\rm NL}=\mu^{\rm L}$). For covariant models, terms that would introduce kinetic or chameleon screening must currently vanish, since the interplay between screening mechanisms is not yet fully understood~\cite{Gratia:2016tgq,Sirera:2026klo}. Other parametrizations, covariant models, and forms of $\mu^{\rm NL}$ can be added by supplying the corresponding functions. In this work, the external inputs are generated with $\mathcal{H}$--\texttt{EFTCAMB}, in which the same EFTofDE parametrizations, G3, and CPL are available.

In the standard workflow, \texttt{PyREFT} checks the stability conditions $c_s^2>0$ and $\alpha>0$ and the sound-horizon condition $k/(aH)>c_s^{-1}$ for the QSA~\cite{Sawicki:2015zya}. The latter is necessary but not sufficient. In the hybrid and full workflows these checks are left to the external solver. A more robust test compares the QSA $(\mu,\Sigma)$ with the full dynamical solutions, and/or the reactions obtained in the full and hybrid workflows~\cite{Bose:2022vwi,deBoe:2026uzq}; we perform both in Sec.~\ref{sec:internal_consistency}.\footnote{Since spherical collapse is treated in the QSA, a fully non-QSA treatment is beyond the scope of this work. The full-versus-hybrid comparison probes differences between the Boltzmann and growth-rescaled linear spectra, which include, but are not limited to, QSA corrections.}

The transition scale $k_\star$ can be supplied directly, computed from user-provided one-loop spectra $P^{\rm MG/pseudo}_{\rm 1-loop}(\bar k, z_f)$, or obtained through the built-in \texttt{PyBird} interface. The interface currently covers scale-independent, Vainshtein-screened models in SPT or EFTofLSS; all validation in this work uses SPT. IR resummation is switched off when computing the one-loop spectra at $\bar k$, following Ref.~\cite{Cataneo:2018cic}. User-adjustable settings and defaults are documented with the code. For the implemented models, the standard workflow takes $\mathcal{O}(1\,{\rm s})$ per redshift, excluding the one-loop calculation, but is not yet optimized for likelihood analyses. 

\subsection{Comparison with \texttt{ReACT}}
\texttt{PyREFT} implements the reaction formalism of \texttt{ReACT}~\cite{Cataneo:2018cic} but differs in how its ingredients are supplied. First, whereas \texttt{ReACT} computes the one-loop spectrum internally with SPT, \texttt{PyREFT} accepts it from external perturbative codes,  allowing the use of different perturbative prescriptions, including both SPT and EFTofLSS calculations. This allows existing perturbative results to be reused and makes it possible to study how the treatment of the quasi-linear regime, for instance SPT versus EFTofLSS, propagates into the reaction.  In particular, it enables future tests of whether an EFTofLSS description improves the matching to the nonlinear regime relative to SPT; we do not perform that comparison here.

Second, \texttt{ReACT} accepts externally supplied linear power spectra, either a $\Lambda$CDM spectrum at $z=0$ or an MG spectrum or transfer function at the target redshift $z=z_f$~\cite{Bose:2022vwi}, and has been interfaced with \texttt{MGCAMB}~\cite{Wang:2024uvw}.  
\texttt{PyREFT}, by contrast, provides a general interface to external cosmological codes, including Einstein--Boltzmann solvers, through spline interpolation of their outputs, so that different EFTofDE parametrizations and covariant models can be treated in the same framework, whose current nonlinear implementation focuses on luminal, Vainshtein-screened Horndeski theories. This also makes it possible to study issues specific to combining the two descriptions, such as retaining $\Omega_{r,0}\neq0$ (as Einstein--Boltzmann solvers do) while spherical collapse and the one-loop calculation assume EdS initial conditions.

For the comparisons in this work, we use the same halo-model ingredients as \texttt{ReACT}: the Sheth--Tormen mass function and virial concentration relation (see Ref.~\cite{deBoe:2026uzq}). The comparisons with \texttt{ReACT} are therefore consistency tests between two implementations, not physical validation, which requires comparison with simulations. Likewise, \texttt{PyREFT} does not prescribe a model for the nonlinear pseudo spectrum. This makes the dependence on the pseudo-spectrum modeling explicit, but means that the accuracy of the final nonlinear prediction also depends on that choice.

\section{Results}
\label{Sec:testing}

We first illustrate the nonlinear boost for representative models, then test the code for internal consistency between workflows (Sec.~\ref{sec:internal_consistency}) and against \texttt{ReACT} (Sec.~\ref{sec:cons_ReACT}), and finally validate it against $N$-body simulations of the $\alpha_i\propto\Omega_{\rm DE}$ models (Sec.~\ref{sec:EFT_Nbody}) and of G3, which also tests a modified background (Sec.~\ref{sec:G3_Nbody}).

We adopt the fiducial cosmology of Ref.~\cite{Ganjoo:2026ugf},
\begin{equation}
\left(H_0,\ \Omega_{b,0}h^2,\ \Omega_{c,0}h^2,\ \sigma_8^{\Lambda\mathrm{CDM}},\ n_s \right)
=
(68.03,\ 0.02226,\ 0.11987,\ 0.822,\ 0.966),
\end{equation}
and fix $\alpha_{K,0}=0.01$, which is unconstrained by the observables considered here; we have checked that this choice preserves the validity of the QSA and avoids ghost and gradient instabilities. The benchmark models are listed in Tab.~\ref{tab:benchmark_models}; G3 and QCDM are defined in Sec.~\ref{Sec:models}. EFT1--5 and G3 are validated against simulations; the other models are tested for numerical consistency only. In comparisons with \texttt{ReACT} and with simulations, we set $\Omega_{r,0}=0$.

We compute  the reaction and the nonlinear boost
\begin{equation}
B(k,z) \equiv
\frac{P_{\rm NL}^{\rm MG}(k,z)}
{P_{\rm NL}^{\Lambda\mathrm{CDM}}(k,z)},
\end{equation}
where, unless stated otherwise, the pseudo and \LCDM{} nonlinear spectra are computed with \texttt{HMcode2020}~\cite{Mead:2015yca,Mead:2016zqy,Mead:2020vgs,Mead:2020qgo}.\footnote{\url{https://github.com/tilmantroester/pyhmcode}} The one-loop spectra are computed in SPT with the modified \texttt{PyBird}~\cite{Verhoeve:2026gtt}. For the pseudo cosmology in Eq.~(\ref{eq:matching}), two prescriptions are possible: the \LCDM{} one-loop spectrum computed with $P_L^{\rm pseudo}$, or the real \emph{unscreened} spectrum, i.e.\ the MG one-loop spectrum computed with the MG cosmology and $P_L^{\rm pseudo}$ but with $\mu_{\Phi,\{2,22,3\}}=0$. The former is better motivated theoretically, while the latter was adopted in Ref.~\cite{Cataneo:2018cic} based on its performance for F5 and is the \texttt{ReACT} default.\footnote{In general, the better-performing choice can be model- and redshift-dependent.} For consistency with \texttt{ReACT}, all figures use the unscreened prescription, which is also the \texttt{PyREFT} default; a boolean option selects the alternative. The two differ by less than $1\%$ for all models considered, but this difference matters at the level of the $N$-body comparison (Secs.~\ref{sec:EFT_Nbody} and~\ref{sec:G3_Nbody}).

\begin{figure}[t]
    \centering
    \includegraphics[width=\linewidth]{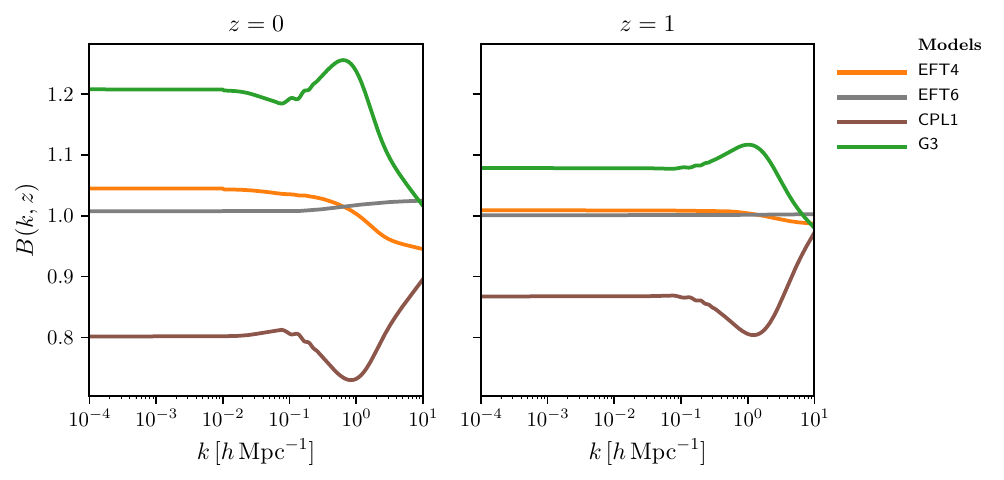}
\caption{Nonlinear boosts from the standard workflow with $\Omega_{r,0} = 0$ for EFT4, EFT6, CPL1, and G3. Left panel: $z = 0$; right panel: $z = 1$.}
    \label{fig:showcase}
\end{figure}

We begin by illustrating the output of \texttt{PyREFT} for four models spanning the cases currently handled by the code: G3, which modifies both background and perturbations and is Vainshtein screened; EFT4 and EFT6, two EFTofDE models with a \LCDM{} background and a running Planck mass of opposite sign ($\alpha_{M,0}=\pm0.2$); and CPL1, which modifies only the background. Fig.~\ref{fig:showcase} shows the nonlinear boosts at $z=0$ and $z=1$, obtained using the standard workflow with $\Omega_{r,0}=0$. On large scales the reaction tends to unity and the boost reduces to the linear ratio, $(D_{\rm MG}/D_\Lambda)^2$ for scale-independent models. At $z=0$ this gives an enhancement of $\sim21\%$ for G3 and $\sim4\%$ for EFT4, and a suppression of $\sim20\%$ for CPL1, whose less negative equation of state slows structure growth. In G3, $\sim16\%$ of the enhancement comes from the background (as checked with QCDM, not shown) and the remaining $\sim4\%$ from $\mu^{\rm L}$. EFT6 stays close to unity because $\alpha_M-\alpha_B=0.04\,a^3$ makes the coupling $(\alpha_M-\alpha_B)^2$ small. At $k\gtrsim0.1\,h\,\mathrm{Mpc}^{-1}$ the one-halo term takes over, with the transition influenced by $k_\star$ from the SPT matching. In G3, enhanced growth produces more massive halos, giving a bump peaking at $\sim26\%$ around $k\sim0.5$--$1\,h\,\mathrm{Mpc}^{-1}$ ($\sim22\%$ of it due to the background), before Vainshtein screening suppresses the fifth force inside halos and the boost returns approximately to unity by $k\sim10\,h\,\mathrm{Mpc}^{-1}$. In CPL1, the deficit of massive halos deepens the suppression around $k\sim1\,h\,\mathrm{Mpc}^{-1}$ before the boost partially recovers. The EFTofDE models show a feature specific to a running Planck mass: deep inside the Vainshtein radius $\mu^{\rm NL}\to m_0^2/M_\star^2$ (Eq.~(\ref{eq:vain})), so screening removes the scalar fifth force but not the modified strength of gravity. At $z=0$, gravity inside halos is weaker than in GR for EFT4 ($\alpha_M>0$) and the boost falls below unity for $k\gtrsim1\,h\,\mathrm{Mpc}^{-1}$, while for EFT6 ($\alpha_M<0$) it rises slightly above unity. At $z=1$ all effects are weaker as dark energy becomes subdominant, but the pattern is the same, with large-scale values of $\sim1.08$ for G3 and $\sim0.87$ for CPL1.

\begin{table}
\centering
\caption{Benchmark models and shorthand labels used throughout this work. EFT1--EFT5 correspond to EFTofDE models with $\alpha_i\propto\Omega_{\rm DE}$, while EFT6 uses $\alpha_i\propto a^{3}$.}
\label{tab:benchmark_models}
\renewcommand{\arraystretch}{1.4}
\setlength{\arraycolsep}{7pt}
\begin{tabular}{ccc}
\toprule
Model & Parameterization & Parameters \\
\midrule
EFT1 & $\alpha_i\propto\Omega_{\rm DE}$ & $(\alpha_{B,0},\alpha_{M,0})=(-0.12,\,0)$ \\
EFT2 & $\alpha_i\propto\Omega_{\rm DE}$ & $(\alpha_{B,0},\alpha_{M,0})=(-0.24,\,0)$ \\
EFT3 & $\alpha_i\propto\Omega_{\rm DE}$ & $(\alpha_{B,0},\alpha_{M,0})=(-0.36,\,0)$ \\
EFT4 & $\alpha_i\propto\Omega_{\rm DE}$ & $(\alpha_{B,0},\alpha_{M,0})=(-0.24,\,0.2)$ \\
EFT5 & $\alpha_i\propto\Omega_{\rm DE}$ & $(\alpha_{B,0},\alpha_{M,0})=(-0.24,\,-0.2)$ \\
EFT6 & $\alpha_i\propto a^3$ & $(\alpha_{B,0},\alpha_{M,0})=(-0.24,\,-0.2)$ \\
\midrule
nDGPm & nDGP & $\Omega_{\rm rc}=1$ \\
CPL1 & CPL & $(w_0,w_a)=(-0.7,\,0)$ \\
CPL2 & CPL & $(w_0,w_a)=(-1.3,\,0.5)$ \\
\bottomrule
\end{tabular}
\end{table}

\subsection{Consistency tests between \texttt{PyREFT} workflows}
\label{sec:internal_consistency}

We now move on to comparing the three workflows, using inputs from $\mathcal{H}$--\texttt{EFTCAMB}, an independent solver, for EFT1--6, CPL1, and G3. CPL2 is excluded because it is unstable in $\mathcal{H}$--\texttt{EFTCAMB}. We show EFT4, EFT6, CPL1, and G3; the comparison residuals for EFT1--3 and EFT5 exhibit similar behaviour.

We start comparing the \emph{standard vs.\ hybrid} workflows. We find that the background and linear EFT functions computed by \texttt{PyREFT} agree closely with those of $\mathcal{H}$--\texttt{EFTCAMB}. Including radiation in the standard workflow for consistency with the Boltzmann code, the nonlinear boosts of the two workflows agree to well below $1\%$ on all scales.

\begin{figure}[t]
    \centering
    \includegraphics[width=\linewidth]{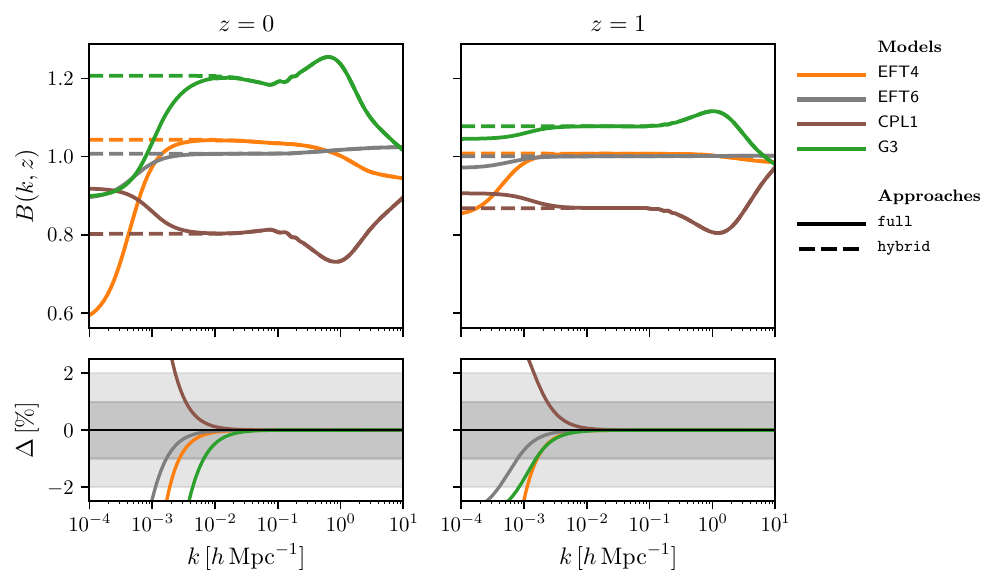}
\caption{Nonlinear boosts from the full (solid) and hybrid (dashed) workflows for EFT4, EFT6, CPL1, and G3. The upper panels show the
boosts, while the lower panels show the corresponding relative differences $\Delta = 100\times(B_\text{full}/B_\text{hybrid}-1)$. Left panel: $z = 0$; right panel: $z = 1$.}
    \label{fig:PNL_full_hybrid_comparison}
\end{figure}

Next, we compare the \emph{full vs.\ hybrid} workflow. The two workflows differ only in the linear spectrum: fully evolved in the Boltzmann solver versus QSA growth rescaling. Their boosts agree to sub-percent level for $k\gtrsim0.01\,h\,\mathrm{Mpc}^{-1}$ (Fig.~\ref{fig:PNL_full_hybrid_comparison}). The deviations on larger scales come from the linear spectra and are also present for CPL1, which has no modified gravity. They therefore reflect horizon-scale effects and dark-energy perturbations in the Boltzmann solution, not only a breakdown of the QSA for the MG sector. As a direct test of the QSA, we compared the fully dynamical $(\mu,\Sigma)$ from $\mathcal{H}$--\texttt{EFTCAMB} with their QSA counterparts, in the large-$k$ limit and including scale dependence, and found sub-percent agreement over the same range.

We finally assess the impact of including or neglecting radiation in the standard workflow. We find that the boost changes by less than $1\%$. The difference comes mainly from the pseudo nonlinear spectrum; the reactions agree closely. For the models considered here, the choice therefore does not affect the results at the percent level. Since this may be model dependent, a general assessment would require a consistent treatment of covariant Horndeski theories without radiation, which is beyond the scope of this work.

\subsection{Consistency tests against \texttt{ReACT}}
\label{sec:cons_ReACT}

We perform consistency tests of the halo model ingredients and the reaction framework by comparing against \texttt{ReACT}~\cite{Cataneo:2018cic}. For this, we modify \texttt{ReACT} to extract the individual halo model ingredients required for this comparison. 

To test the numerical pipeline across a broad range of cosmological scenarios, in our comparison with \texttt{ReACT} we consider  nDGP, CPL and QCDM/G3 models, as specified in Tab.~\ref{tab:benchmark_models} along with their labels. The model parameters are chosen within the ranges for which \texttt{ReACT} models have been validated against \(N\)-body simulations~\cite{Cataneo:2018cic}. In this way, we avoid introducing an additional source of uncertainty, ensuring that any discrepancy reflects differences between the implementations rather than limitations of the \texttt{ReACT} prediction itself. 

We first compare the halo-model ingredients. For the above models, the two codes agree to $\lesssim 0.015\%$ for $\delta_{\rm c}$ and $\lesssim 0.15\%$ for $\Delta_{\rm vir}$ at both $z=0$ and $z=1$. The resulting halo mass functions and one-halo terms agree at the sub-percent level across the relevant mass and scale ranges. In particular, the ratio to the pseudo counterpart remains well below the sub-percent level, as required by the reaction approach.

\begin{figure}[htbp]
    \centering
    \includegraphics[width=\linewidth]{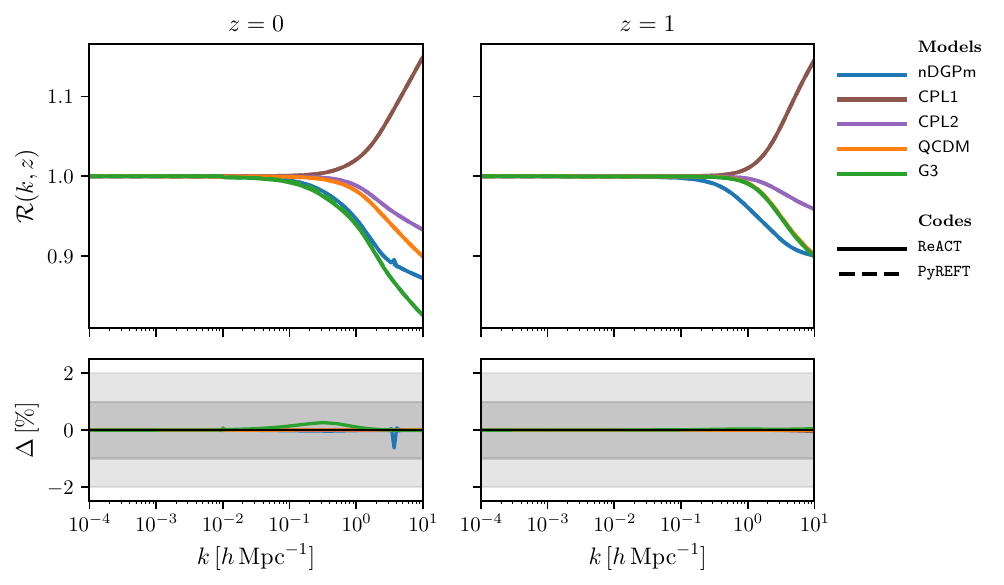}
\caption{Comparison of the reactions computed with \texttt{ReACT} (solid) and \texttt{PyREFT} (dashed) for nDGPm, CPL1, CPL2, QCDM, and G3. The upper panels show the reactions, while the lower panels show the corresponding relative differences $\Delta \, 
[\%] \equiv 100 \times \left(\mathcal{R}_\text{\texttt{PyREFT}}/\mathcal{R}_\text{\texttt{ReACT}} - 1\right)$, with the light and dark regions indicating the $2\%$ and $1\%$ residual bands, respectively; the same convention applies to the subsequent figures. Left panel: $z = 0$; right panel: $z = 1$.}
    \label{fig:reaction_ReACT_comparison}
\end{figure}

Building on this agreement at the level of the individual halo-model ingredients, Fig.~\ref{fig:reaction_ReACT_comparison} shows sub-percent agreement between the \texttt{PyREFT} and \texttt{ReACT} reactions for all models at both \(z=0\) and \(z=1\). The largest residual, $\sim0.25\%$ for G3 at $z=0$, originates in the one-loop spectra, whose small differences are amplified through $k_\star$: using the \texttt{ReACT} SPT spectra in \texttt{PyREFT} removes it. Converting our vertices $\mu_{\Phi,2}$ and $\mu_{\Phi,22}$ to the \texttt{ReACT} kernels $\gamma_{2}$ and $\gamma_3$ (App.~\ref{app:kernel_comparison}), we find agreement for $\gamma_2$ but not for $\gamma_3$: Eq.~(51) of Ref.~\cite{Atayde:2024tnr} has a coefficient $72$ where Eq.~(\ref{eq:lumH-g23}) gives $216$. With this coefficient updated in \texttt{ReACT}, the G3 residual drops to the level found for the other models. For nDGP, our kernels agree with Ref.~\cite{Bose:2016qun}, consistent with the smaller residual. The small spike in the nDGPm \texttt{ReACT} reaction at $z=0$ is numerical: it originates in the one-halo term and disappears on a coarser $k$-grid.

 We further verify the consistency of the pseudo cosmology construction between \texttt{PyREFT} and \texttt{ReACT} at both the linear and nonlinear levels, considering all tested models at $z=0$ and $z=1$. 
The pseudo linear spectra agree closely, and the nonlinear boosts show the same sub-percent code-to-code consistency as the reactions.

\subsection{$\alpha_i \propto \Omega_{\rm DE}$ validation against \texttt{ECOSMOG-EFT}}
\label{sec:EFT_Nbody}
\begin{figure}[htbp]
    \centering
    \includegraphics[width=\linewidth]{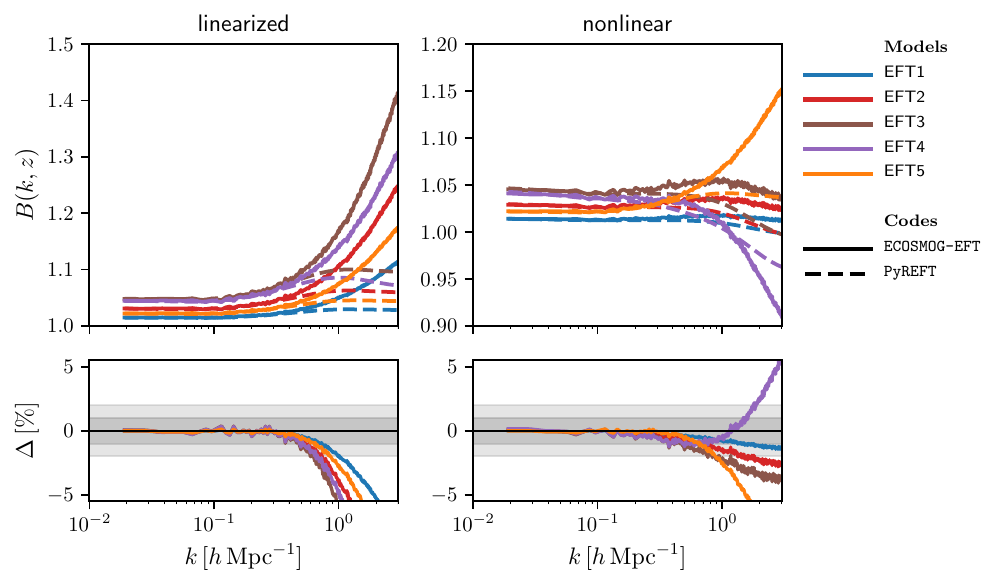}
\caption{Comparison of the nonlinear power-spectrum boosts at $z=0$ computed using \texttt{PyREFT} (dashed) and \texttt{ECOSMOG-EFT} (solid) for EFT1--5. The upper panels show the boosts, while the lower panels show the corresponding relative differences $\Delta \, 
[\%] \equiv 100 \times \left(B_\text{\texttt{PyREFT}}/B_\text{\texttt{ECOSMOG-EFT}} - 1\right)$. Left panel: linearized case; right panel: nonlinear case. The y-axis limits differ between panels for visual clarity.}
    \label{fig:PNL_ECOSMOG_comparison}
\end{figure}

We compare the boosts for EFT1--5 with the \texttt{ECOSMOG-EFT} simulations of Ref.~\cite{Ganjoo:2026ugf}, using the data of their Figs.~9 and~10 provided by the authors. In the \emph{linearized} case, $\mu^{\rm NL} = \mu^{\rm L}$ and $\mu_{\Phi,\{2,22,3\}}=0$; in the \emph{nonlinear} case, Vainshtein screening is included. Since the simulated pseudo spectra are not available, the pseudo and \LCDM{} nonlinear spectra are taken from \texttt{HMcode}. Some modeling errors may cancel in the boost, but the \texttt{HMcode} spectra still contribute uncertainty to the residuals in Fig.~\ref{fig:PNL_ECOSMOG_comparison}.

In the linearized case, the residuals are sub-percent up to $k\sim0.5\,h\,\mathrm{Mpc}^{-1}$, with excursions approaching $1\%$ around $k\sim0.4\,h\,\mathrm{Mpc}^{-1}$ that likely reflect noise in the simulations. They grow to $2$--$5\%$ at $k\sim1\,h\,\mathrm{Mpc}^{-1}$ and exceed $5\%$ beyond. The \texttt{PyREFT} reactions and boosts agree with the unscreened EFTofDE implementation in \texttt{ReACT}, including the $\alpha_i\propto\Omega_{\rm DE}$ parametrization of Ref.~\cite{deBoe:2026uzq}, to better than $0.05\%$ for $k\lesssim10\,h\,\mathrm{Mpc}^{-1}$. The simulation residuals therefore appear to arise from modeling ingredients shared by the two reaction implementations and/or from the \texttt{HMcode} pseudo spectra; this comparison does not isolate those contributions. Comparing against simulated pseudo spectra would help separate them.

In the nonlinear case, the agreement is sub-percent for $k \lesssim 0.4\,h\,\mathrm{Mpc}^{-1}$ and within $2\%$ up to $k \sim 0.8\,h\,\mathrm{Mpc}^{-1}$, extending the $2\%$ range relative to the linearized case. Using the \LCDM{} pseudo one-loop spectrum extends the $2\%$ range to $k\sim0.9\,h\,\mathrm{Mpc}^{-1}$. At $1 \lesssim k \lesssim 3\,h\,\mathrm{Mpc}^{-1}$, EFT1--3 remain within $\sim5\%$ of the simulations. The largest deviations occur for EFT4 and EFT5, the two models with $\alpha_{M}\neq0$, which deviate in opposite directions. In these models, $\mu^{\rm NL}\to m_0^2/M_\star^2\neq1$ deep inside the Vainshtein radius (Eq.~(\ref{eq:vain})), so the running Planck mass modifies collapse even in the screened regime. The opposite signs of the residuals for $\alpha_{M,0}=\pm0.2$ track the running Planck mass. To investigate whether the discrepancy originates in our implementation, we also implemented Vainshtein screening in our \texttt{ReACT} version as a preliminary cross-check. This implementation agrees with \texttt{PyREFT} to $\lesssim0.15\%$ (and to $\lesssim0.05\%$ except for EFT4). As in the linearized case, this agreement points to limitations of the reaction model and/or the \texttt{HMcode} pseudo spectra as the likely source of the simulation residuals.

\subsection{G3 validation against \texttt{EFT-RAMSES}}
\label{sec:G3_Nbody}

We consider \texttt{EFT-RAMSES}~\cite{Woodcock:2026lpv} simulations for \LCDM{}, G3, and the pseudo cosmology of G3. The initial linear power spectra are generated at $z_{\rm ini}=100$, following the procedure of Ref.~\cite{Cataneo:2018cic}. For the \texttt{EFT-RAMSES} simulations, we use a box size of $L_{\rm box}=400\,\mathrm{Mpc}\,h^{-1}$ with $N_p^3=512^3$ particles. The initial conditions and the nonlinear power spectra measured from particle snapshots are generated using \texttt{POWMES}~\cite{Colombi:2008dw}.

\begin{figure}[htbp]
    \centering
    \includegraphics[width=0.85\linewidth]{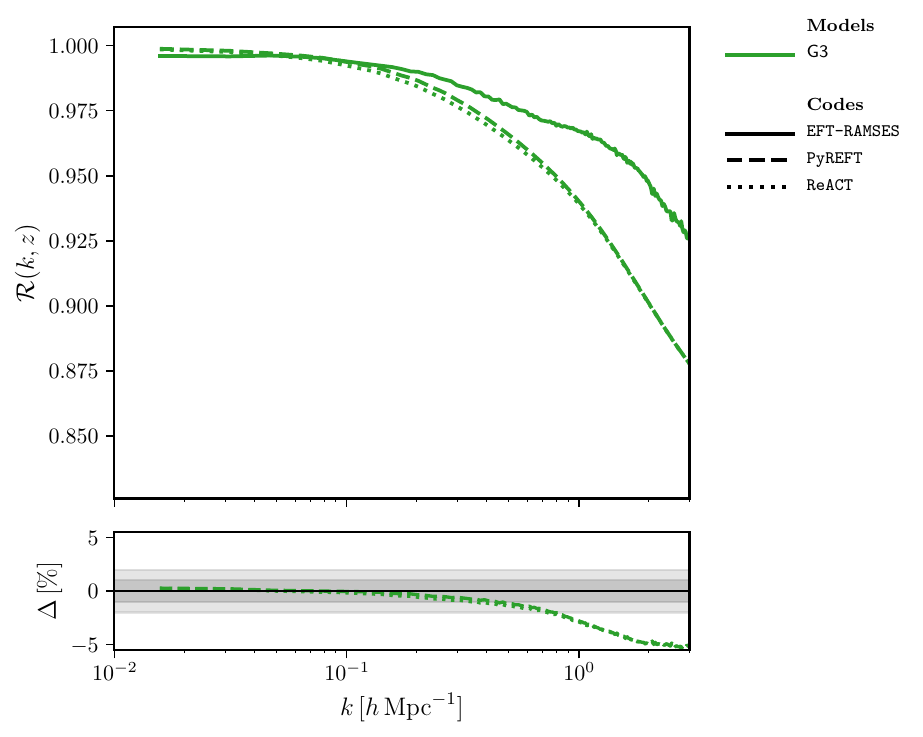}
\caption{Comparison of the reaction at $z=0$ computed using \texttt{EFT-RAMSES} (solid), \texttt{PyREFT} (dashed) and \texttt{ReACT} (dotted) for the G3 model. The reaction from \texttt{EFT-RAMSES} is obtained by dividing the nonlinear G3 and pseudo power spectra measured from the simulations. The upper panel shows the reactions, while the lower panel shows the differences with the simulations $\Delta \, 
[\%] \equiv 100 \times \left(\mathcal{R}_\text{\texttt{PyREFT}/\texttt{ReACT}}/\mathcal{R}_\text{\texttt{EFT-RAMSES}} - 1\right)$.}
    \label{fig:PNL_EFT-RAMSES_comparison}
\end{figure}

Fig.~\ref{fig:PNL_EFT-RAMSES_comparison} compares the reaction at $z=0$ from simulations (defined as the ratio of the MG and pseudo spectrum), \texttt{PyREFT}, and \texttt{ReACT}. We include \texttt{ReACT} because G3 exhibits the largest residual difference with \texttt{PyREFT}. Both codes agree with the simulation results at the sub-percent level up to $k \lesssim 0.4\,h\,\mathrm{Mpc}^{-1}$. At larger wavenumbers, both increasingly underpredict the reaction, with deviations of $\sim 2\%$ at $k\sim 0.8\,h\,\mathrm{Mpc}^{-1}$, increasing to $\sim 3\%$ at $k\sim 1\,h\,\mathrm{Mpc}^{-1}$ and $\sim 5\%$ at $k\sim 3\,h\,\mathrm{Mpc}^{-1}$. This behavior is similar to that observed in Refs.~\cite{Atayde:2024tnr,Atayde:2026dle}. In addition, we find that using the pseudo one-loop spectrum instead of the real unscreened spectrum extends the sub-percent regime to $k \sim 0.6\,h\,\mathrm{Mpc}^{-1}$. 

We also compute the nonlinear boosts with \texttt{HMcode} spectra for both \LCDM{} and the G3 pseudo cosmology. At $z=1$, this shows sub-percent agreement with the simulated boost up to $k\sim0.8\,h\,\mathrm{Mpc}^{-1}$, with residuals reaching $\sim5\%$ at $k\sim3\,h\,\mathrm{Mpc}^{-1}$. At $z=0$, using \texttt{HMcode} shortens the sub-percent range from $k\sim0.4$ to $k\sim0.1\,h\,\mathrm{Mpc}^{-1}$ relative to using the simulation-measured pseudo and \LCDM{} spectra. This illustrates how the pseudo-spectrum choice affects the accuracy of the final boost.

\section{Conclusion}
\label{Sec:conclusion}

We have presented \texttt{PyREFT}, a modular implementation of the halo-model reaction framework for Vainshtein-screened luminal Horndeski models. The reaction calculation is separated from the background, linear perturbations, linear spectrum, and one-loop input, which can be computed internally for benchmark models or supplied by external solvers. We demonstrated the latter workflow with $\mathcal{H}$--\texttt{EFTCAMB} and the modified-gravity extension of \texttt{PyBird}. Although the interface can accept EFTofLSS counterterms, the results in this paper use SPT; the effect of those counterterms on the nonlinear prediction remains to be validated.

Our tests address implementation consistency and physical accuracy separately. The three workflows agree at sub-percent level over the scales where their inputs are expected to match; the full-versus-hybrid comparison also shows where large-scale differences enter through the fully evolved linear spectrum. Neglecting radiation changes the boost by less than $1\%$ for the models tested. Separately, \texttt{PyREFT} reproduces \texttt{ReACT} to better than $0.3\%$ for the benchmark models at $z=0$ and $z=1$. This code-to-code agreement is a consistency check, not a validation against the true nonlinear spectrum. The comparison also identifies a missing sum over cyclic permutations in the published G3 $\gamma_3$ kernel and its \texttt{ReACT} implementation; updating the coefficient in \texttt{ReACT} reduces the residual between the implementations.

Against simulations, the nonlinear boosts for the screened $\alpha_i\propto\Omega_{\rm DE}$ models agree at the $1\%$ level up to $k\simeq0.4\,h\,\mathrm{Mpc}^{-1}$ and at the $2\%$ level up to $k\simeq0.8\,h\,\mathrm{Mpc}^{-1}$. For G3, these ranges apply to the reaction measured directly from the simulated G3 and pseudo spectra. At larger wavenumbers, residuals reach several percent. The simulated pseudo spectra are unavailable for the EFTofDE comparison, so its boost residuals retain an uncertainty from the use of $\texttt{HMcode}$. Based on the G3 comparison and previous $\texttt{ReACT}$ studies (see, e.g.,~\cite{Cataneo:2018cic}), we expect the use of simulated pseudo spectra to maintain or improve the current level of agreement, although this remains to be explicitly demonstrated for EFTofDE.

Natural extensions include validating EFTofLSS matching and counterterm calibration; improving the treatment of the running Planck mass in the screened regime; extending the framework to multiple screening mechanisms, massive neutrinos, and internally modeled nonlinear pseudo spectra; and further optimizing the code for likelihood analyses and the exploration of larger model spaces.

\acknowledgments

We thank Himanish Ganjoo for providing the $N$-body simulations for the EFTofDE models from Ref.~\cite{Ganjoo:2026ugf}, and Baojiu Li for performing the $N$-body simulations for the G3 model used in our validation tests with \texttt{EFT-RAMSES}~\cite{Teyssier:2001cp,Woodcock:2026lpv}. DdB, SV, and AS acknowledge support from the European Research Council under the Horizon Europe ERC Consolidator Grant “Gravitational Physics from the Universe Large scales Evolution” (Grant No. 101126217 — GraviPULSE).

\appendix

\section{Hu--Sawicki $f(R)$ gravity}
\label{app:fR}

The $f(R)$ Lagrangian can be written in terms of the Horndeski functions~\cite{OHanlon:1972xqa,Chiba:2003ir,DeFelice:2011hq}:
\begin{equation}
G_2 = -\frac{m_0^{2}}{2}\left(Rf_R - f \right),\quad
G_3 = 0,\quad
G_4 = \frac{m_0^{2}}{2} \left(1 + f_R \right),\quad
G_5 = 0,
\end{equation}
where $f_R \equiv df/dR$. A commonly studied realization satisfying stability and Solar System constraints is the Hu--Sawicki $f(R)$ model~\cite{Hu:2007nk}:
\begin{equation}
f(R) = -2\Lambda - \bar{f}_{R \h 0}\frac{\bar{R}_0^2}{R},
\end{equation}
where $\Lambda$ is an effective cosmological constant, $\bar{R}_0$ the present-day background Ricci scalar, and $\bar{f}_{R \h 0}\equiv f_R(\bar{R}_0)$.

In the linear regime, the Hu--Sawicki $f(R)$ model is described by the scale-dependent modification~\cite{Lombriser:2013wta}
\begin{equation}
\mu^{\mathrm{L}} =
\left.
\frac{4k^2 + 3m^2 a^2}{3(1+ f_R)(k^2 + m^2 a^2)}
\right|_{R = \bar{R}},
\qquad
m^2 \equiv \frac{1}{3f_{RR}}.
\end{equation}

In the nonlinear regime, for the Hu--Sawicki $f(R)$ model, one finds the thin-shell condition for Chameleon screening~\cite{Khoury:2003rn, Lombriser:2013wta}:
\begin{equation}
\frac{\Delta R_{\rm TH}}{R_{\rm TH}} \approx
\frac{|\bar{f}_{R \h 0}|\, a^{7}}{\Omega_{m,0} (H_0 R_{\rm TH})^2}\,x_{h}
\left[
\left(
\frac{1 + C}
{x_{\mathrm{env}}^{-3} + C a^3}
\right)^{2}
-
\left(
\frac{1 + C}
{x^{-3}_h + C a^3}
\right)^{2}
\right] \ll 1,
\label{eq:RRTH}
\end{equation}
where $x_{\mathrm{env}/h} \equiv 1 + (a_i/a)y_{\mathrm{env}/h}$ and $C \equiv 4\Omega_{\Lambda,0}/\Omega_{m,0}$. Introducing $y \equiv R/R_i - a/a_i$, Eq.~(\ref{eq:nonlin-deltam}) can be recast as a differential equation for $y$ (see Eq.~(2.9) of Ref.~\cite{deBoe:2026uzq}). We first solve this equation for $y_{\mathrm{env}}$, assuming a $\LCDM{}$ environment with $\mu^{\mathrm{NL}}=1$, and then determine $y_h$ by including the nonlinear modification~\cite{Lombriser:2013wta}, encoded in
\begin{equation}
\mu^{\mathrm{NL}} =
1 + \frac{1}{3}
\min\!\left[
1 \, , \,
\left(\frac{\Delta R_{\mathrm{TH}}}{R_{\mathrm{TH}}}\right)^3
- 3\left(\frac{\Delta R_{\mathrm{TH}}}{R_{\mathrm{TH}}}\right)^2
+ 3\left(\frac{\Delta R_{\mathrm{TH}}}{R_{\mathrm{TH}}}\right)
\right].
\end{equation}

\section{Comparison of Kernels with \texttt{ReACT}}
\label{app:kernel_comparison}

In this appendix, we derive $\gamma_{2,3}$ (see, e.g., Refs.~\cite{Bose:2016qun,Bose:2018orj,Atayde:2024tnr}) from our expressions for $\mu_{\Phi,\{2,22\}}$ in nDGP and luminal Horndeski gravity. For these models, $\mu_{\Phi,3}=0$. Performing the $\vec{k}_2$-integral in the term proportional to $\mu_{\Phi,22}$ in Eq.~(\ref{eq:sec2.poisson_fourier}), and then relabeling $\vec{q}_1 \to \vec{k}_2$ and $\vec{q}_2 \to \vec{k}_3$, we obtain
\begin{equation} 
-\frac{k^2}{a^2 H^2} \Phi(\vec{k}, a) = \mu_{\Phi} \frac{3 \Omega_m}{2} \delta(\vec{k}, a) + S(\vec{k}),
\end{equation}
where
\begin{align}
S(\vec{k}) &= \mu_{\Phi,2} \left( \frac{3 \Omega_m}{2} \right)^2 \int \frac{d^3 \vec{k}_1 \, d^3 \vec{k}_2}{(2\pi)^3} \, \delta_D(\vec{k} - \vec{k}_{12}) \, \tilde{\gamma}_2(\vec{k}_1, \vec{k}_2) \, \delta(\vec{k}_1, a) \, \delta(\vec{k}_2, a) \notag \\
&\quad + \mu_{\Phi,22} \left( \frac{3 \Omega_m}{2} \right)^3 \int \frac{d^3 \vec{k}_1 \, d^3 \vec{k}_2 \, d^3 \vec{k}_3}{(2\pi)^6} \, \delta_D(\vec{k}-\vec{k}_{123})\tilde{\gamma}_2(\vec{k}_1, \vec{k}_{23}) \, \tilde{\gamma}_2(\vec{k}_2, \vec{k}_3) \notag \\
&\qquad \qquad \hspace{4.9cm} \times \delta(\vec{k}_1, a) \, \delta(\vec{k}_2, a) \, \delta(\vec{k}_3, a).
\end{align}

Let $\mu_{i,j}$ denote the cosine of the angle between $\vec{k}_i$ and $\vec{k}_j$.  For nDGP, we obtain:\footnote{Note that Eq.~(2.39) of Ref.~\cite{Bose:2016qun} contains $1-\mu_{1,2}^2$, which should read $1-\mu_{2,3}^2$, as in Refs.~\cite{Bose:2018orj,Atayde:2024tnr}. The latter form is consistent with the \texttt{ReACT} source code in \texttt{reactions/src/BeyondLCDM.cpp}.}
\begin{align}\label{eq:ndgp-g23}
\gamma_2(\vec{k}, \vec{k}_1, \vec{k}_2; a) &= -\frac{H_0^2}{24\Omega_{\rm rc}\beta^3 H^2}\left(\frac{\Omega_{m,0}}{a^3} \right)^2 \left(1 - \mu_{1,2}^2\right), \notag \\     
\gamma_3(\vec{k}, \vec{k}_1, \vec{k}_2, \vec{k}_3; a) &=  \frac{H_0^2}{144\Omega_{\rm rc}^2 H^2 \beta^5} \left( \frac{\Omega_{m,0}}{a^3} \right)^3 \left(1 - \mu_{1,23}^2\right) \left(1 - \mu_{2,3}^2\right),
\end{align}
while for luminal Horndeski gravity,
\begin{align}\label{eq:lumH-g23}
\gamma_2(\vec{k}, \vec{k}_1, \vec{k}_2; a) &= \frac{9(\alpha_M - 2\alpha_B)(\alpha_B - \alpha_M)^3}{(\alpha c_s^2)^3} \left(\frac{H_0}{H} \frac{m_0}{M_\star}\right)^4 \left( \frac{\Omega_{m,0}}{a^3} \right)^2 \left(1 - \mu_{1,2}^2\right), \notag \\    
\gamma_3(\vec{k}, \vec{k}_1, \vec{k}_2, \vec{k}_3; a) &= \frac{54(\alpha_M - 2\alpha_B)^2 \left(\alpha_M -\alpha_B \right)^4}{(\alpha c_s^2)^5} \left(\frac{H_0}{H} \frac{m_0}{M_\star}\right)^6 \left( \frac{\Omega_{m,0}}{a^3} \right)^3 \notag \\
&\qquad \qquad \hspace{4cm} \times \left(1 - \mu_{1,23}^2\right) \left(1 - \mu_{2,3}^2\right).
\end{align}

For nDGP, Eq.~(\ref{eq:ndgp-g23}) is consistent with Refs.~\cite{Bose:2016qun,Bose:2018orj}. For luminal Horndeski, Ref.~\cite{Atayde:2024tnr} considers G3, a specific model with $\alpha_M = 0$. Specializing Eq.~(\ref{eq:lumH-g23}) to this case, the prefactors become $-18\alpha_B^4/(\alpha c_s^2)^3$ for $\gamma_2$ and $216\alpha_B^6/(\alpha c_s^2)^5$ for $\gamma_3$, with the remaining dependence unchanged. Our $\gamma_2$ coincides with Eq.~(50) of Ref.~\cite{Atayde:2024tnr}. Their Eq.~(51) gives $\gamma_3$ as a single, unsymmetrized term with coefficient $72\alpha_B^6/(\alpha c_s^2)^5$, although the kernels are stated to be symmetric in the $\vec k_i$. This is the correct coefficient per term of the kernel summed over cyclic permutations of $(\vec k_1,\vec k_2,\vec k_3)$; written as a single term, as in Eq.~(\ref{eq:lumH-g23}) and in \texttt{ReACT}, the coefficient is $216\alpha_B^6/(\alpha c_s^2)^5$.

As a cross-check, we also derived $\gamma_{2,3}$ for Vainshtein-screened luminal Horndeski directly from Refs.~\cite{Bose:2016qun,Takushima:2015iha}, which reproduces Eq.~(\ref{eq:lumH-g23}). The G3 implementation in \texttt{ReACT} (\texttt{reactions/src/BeyondLCDM.cpp}) is symmetric only under $\vec{k}_2\leftrightarrow\vec{k}_3$, i.e.\ it uses the single-term convention, as does the \texttt{ReACT} nDGP implementation, with which we agree.

\bibliographystyle{JHEP}
\bibliography{references}

\end{document}